%% file: main.tex
\documentclass[aps,prx,reprint,superscriptaddress,longbibliography]{revtex4-2}

\PassOptionsToPackage{T5}{fontenc}
\input{preamble}
\usepackage{colortbl}
\newcommand{\sqn}{\mathrm{SQN}}
\newcommand{\sqnvec}{\mathbf{SQN}}

\begin{document}

\title{Quantum number based machine learning of observables}

\newcommand{\TorontoChemistry}{Department of Chemistry, University of Toronto, Toronto, Ontario, Canada}
\newcommand{\TorontoPhysics}{Department of Physics, University of Toronto, Toronto, Ontario, Canada}
\newcommand{\TorontoMaterials}{Department of Materials Science and Engineering, University of Toronto, Toronto, Ontario, Canada}
\newcommand{\VectorInstitute}{Vector Institute for Artificial Intelligence, Toronto, Ontario, Canada}
\newcommand{\AccelerationConsortium}{Acceleration Consortium, University of Toronto, Toronto, Ontario, Canada}
\author{Thomas Schnake}
\email{t.schnake@utoronto.ca}
\affiliation{\TorontoChemistry}
\affiliation{\VectorInstitute}
\affiliation{\AccelerationConsortium}
\author{Alastair J. A. Price}
\affiliation{\TorontoChemistry}
\affiliation{\VectorInstitute}
\affiliation{\AccelerationConsortium}
\author{O. Anatole von Lilienfeld}
\email{anatole.vonlilienfeld@utoronto.ca}
\affiliation{\TorontoChemistry}
\affiliation{\TorontoMaterials}
\affiliation{\TorontoPhysics}
\affiliation{\VectorInstitute}
\affiliation{\AccelerationConsortium}

\begin{abstract}
Quantum numbers specify the various solutions to Schr\"odinger's equation. Yet their use in common machine learning (ML) electronic ground-state models has remained elusive despite molecular and materials properties exhibiting kinks or discontinuities whenever diabatic quantum states cross spontaneously.
We introduce symmetry-based quantum numbers (SQN) in order to identify diabatic states which render the prediction of quantum properties learnable by virtue of guaranteed smoothness. 
Molecular energies and forces along relevant distortion vectors can be tracked  more effectively with SQNs than  with more conventional complex, costly, and sometimes ill-defined wavefunction overlap tracking. 
Inclusion of SQN in expert mixture ML models reduces prediction errors by several orders of magnitude across various downstream learning tasks.
We demonstrate the applicability of this approach for excited states of a particle in a box, for molecular orbital energies and forces in benzene and its BN-doped derivatives, and for ground and excited states along the [2+2] condensation reaction path  of cis-2-butene.
\end{abstract}

\maketitle

\section{Introduction}
Born's interpretation of quantum mechanics assigns probabilities to energy measurement outcomes associated with the different eigenstate solutions of Schr\"odinger's equation~\cite{Griffiths_Schroeter_2018}.
For hydrogen-like atoms, each such solution can be labelled by its quantum numbers:
 \beq
 \mathcal{H}\Psi_{q} = \epsilon_{q} \Psi_{q}
 \eeq

where $q = (n,l,m_l,m_s)$ specifies the \emph{principal}, \emph{azimuthal}, \emph{magnetic}, and \emph{spin} quantum numbers. This characterization, together with the Aufbau principle, shaped the periodic table. In general, quantum numbers of eigensolutions of a Hamiltonian are the eigenvalues of observables that commute with the Hamiltonian (see Ref.~\cite{Larkoski_2022}, Sec.~8.7.1), as illustrated by prior symmetry analyses of molecular orbitals~\cite{casanova2010quant_symmetry,alemany2012cont_symmetry}. Equivariant ML models can also use molecular orbital coefficients to predict orbital energies and characterize orbitals~\cite{king2025cart_equivarian}. Although ML has already been applied to molecular excited states~\cite{10.1021/acs.jpclett.0c00527,martyka2026omnip3xuniversalneuralnetwork,sheng2026su2equivariantspinormessagepassing}, the use of quantum numbers to distinguish the states being learned remains underexplored.

\begin{figure*}[!t]
  \centering
  \includegraphics[width=\textwidth]{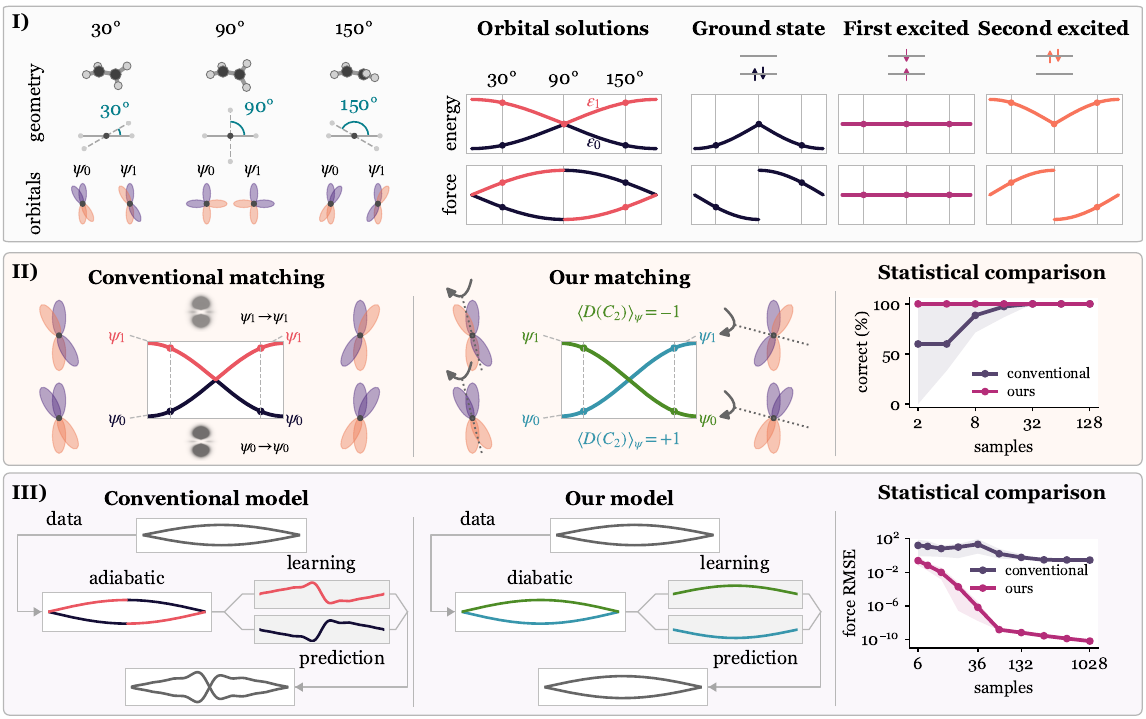}
  \caption{Orbital states, matching, and force prediction along ethylene torsion.
\textbf{I)} Geometries and orbitals are shown at $30^\circ$, $90^\circ$, and $150^\circ$. On the right, the energy and force curves show what happens when the energy ranks exchange at $90^\circ$.
\textbf{II)} The diagrams compare overlap-based and symmetry-based orbital matching across the crossing. The plot shows assignment accuracy versus the number of sampled geometries.
\textbf{III)} The fits compare direct regression by energy rank with regression on symmetry-labelled states for ground- and doubly excited-state forces. The learning curves show test error versus the number of training geometries. See Appendix~\ref{app:ethylene_overview} for experimental details.}
  \label{fig:contributions_placeholder}
\end{figure*}

ML has greatly advanced the chemical and physical sciences, as reflected in the 2024 Nobel Prizes in Physics and Chemistry (see Ref.~\cite{NobelFoundationAnnualReport2024}, p.~6).
ML models now play a major role in predicting molecular and materials properties~\cite{Schtt2017SchNetA,chmiela2017sgdml_ff,batzner2022nequip,batatia2025mace, frank2024Socrates}. 
Many ML interatomic potentials are trained to reproduce ground-state potential energy surfaces and their associated forces across atomic configurations~\cite{chmiela2017sgdml_ff,batzner2022nequip,batatia2025mace}.
When learning energy surfaces across geometries, the choice of state labels matters. A fixed energy rank can switch from one state to another at a crossing. If the energies of the two states have different slopes, this switch produces a kink in the energy and a jump in the corresponding force. One approach to this problem reconstructs intersecting energy surfaces from smooth, permutation-invariant functions of the energies~\cite{gutleb2026paramet}. Figure~\ref{fig:contributions_placeholder}~I) illustrates this effect along the torsion of ethylene. At $90^\circ$, two diabatic states exchange energy ranks, producing a kink in the ground-state energy and a jump in the corresponding torsional force. Many ML models are designed to represent smooth functions, facilitating gradient-based optimization and the evaluation of forces as energy derivatives~\cite{Schtt2017SchNetA,batzner2022nequip,batatia2025mace,frank2024Socrates}.

Perturbation theory~\cite{rellich1937stoerungstheorie} establishes smooth continuation of eigensolutions along analytic one-parameter Hamiltonian paths, providing a basis for tracking individual diabatic states. Their smooth energies $\epsilon$ can be identified by following the corresponding eigensolutions $\Psi$~\cite{schaetzle2026excited_states,seal2026machinelearningcompleteactivespace}. Yet, these wavefunctions depend on $3N$ spatial coordinates for $N$ electrons, making their representation increasingly demanding as the system grows. Energies, forces, and other properties can in principle be computed from the wavefunctions, at additional computational cost. Requiring wavefunctions for property prediction can undermine a central motivation for ML: reducing the cost of predicting properties relative to explicit electronic-structure calculations. Related approaches use property-based diabatization to improve excited-state predictions~\cite{Srsen2024Diabatization} or learn symmetry-adapted quasidiabatic Hamiltonians~\cite{guan2029nn_quasi_diabatic}.

We characterize the eigensolutions $\Psi$ of the Hamiltonian by their expectation values of representations $D(g)$ of symmetry operations $g$, i.e. by $\langle D(g) \rangle_\Psi$. The set of symmetry operations $g \in G$ depends on the system and the path under study. We call this characterization Symmetry-based Quantum Numbers (SQN). 

We show that SQN track diabatic states along one-parameter paths more effectively than standard methods such as overlap tracking. Figure~\ref{fig:contributions_placeholder}~II) illustrates this for ethylene torsion, where symmetry-based matching is less sensitive to sampling density and overlap matching is more reliable between closely spaced geometries. Our tracking rule for generic path segments follows from the von Neumann--Wigner non-crossing rule~\cite{vonNeumann1993}, and we introduce a separate rule for non-generic segments that contain points of higher symmetry.

Combined with the energy spectrum, SQN can also be used to predict the Hamiltonian.
Alemany and co-workers~\cite{alemany2012cont_symmetry} have also shown that symmetry responses help interpret changes in electronic structure under molecular distortions.
Together, these examples show that symmetry responses can capture the information relevant to these applications without requiring the full wavefunction representation.

We show that incorporating SQN only during training reduces prediction errors by several orders of magnitude across different downstream ML tasks. Figure~\ref{fig:contributions_placeholder}~III) illustrates this for force prediction along the ethylene torsion. We fit the properties of each diabatic state separately and learn which state supplies the force for a given energy rank at a new geometry. We then use SQN to follow excited states and learn their properties in a one-particle system, to predict molecular orbital energies and forces in benzene and its BN-doped derivatives, and to track ground and excited states along the approach of two cis-2-butene molecules on a [2+2] cycloaddition path.

\begin{table*}[!tp]
  \centering
  \caption{Orbital matching agreement with the dense reference for 18 rings per electronic-structure model. Sampling budgets give randomly sampled geometries per rank and sweep. Entries show mean agreement (\%) with one sample standard deviation over three seeds as a subscript in percentage points. Bold indicates the higher mean within each comparison, with both means bold for ties. Percentages in parentheses give the share of sampled intervals in each section type, averaged across rings and sampling trials. Non-regular intervals span a higher-symmetry point. Appendix Figure~\ref{fig:intramolecular_matching} gives the full comparison for random and equidistant sampling.}
  \label{tab:intramolecular_matching}
  \newcommand{\matchscore}[2]{$#1_{\pm #2}$}
  \newcommand{\bestmatchscore}[2]{\matchscore{\mathbf{#1}}{#2}}
  \setlength{\tabcolsep}{7pt}
  \begin{tabular}{@{}lcccccc@{}}
    \toprule
    & \multicolumn{2}{c}{5 samples} & \multicolumn{2}{c}{80 samples} & \multicolumn{2}{c}{1,600 samples} \\
    \cmidrule(lr){2-3}\cmidrule(lr){4-5}\cmidrule(l){6-7}
    & \textit{SQN} & \textit{Overlap} & \textit{SQN} & \textit{Overlap} & \textit{SQN} & \textit{Overlap} \\[2pt]
    \multicolumn{7}{@{}l}{\textbf{H\"uckel}} \\
    \textit{Regular Sections}\, {\scriptsize (98.4\%)} & $\mathbf{100}$ & \matchscore{99.666}{0.084} & $\mathbf{100}$ & $\mathbf{100}$ & $\mathbf{100}$ & $\mathbf{100}$ \\[2pt]
    \textit{Non-Regular Sections}\, {\scriptsize (1.6\%)} & \bestmatchscore{97.24}{0.64} & \matchscore{96.90}{1.07} & $\mathbf{100}$ & $\mathbf{100}$ & $\mathbf{100}$ & $\mathbf{100}$ \\[2pt]
    \arrayrulecolor{black!35}
    \cmidrule[0.12pt](l{3pt}r{3pt}){1-7}
    \arrayrulecolor{black}
    \textit{All Sections} & \bestmatchscore{99.794}{0.045} & \matchscore{99.460}{0.077} & $\mathbf{100}$ & $\mathbf{100}$ & $\mathbf{100}$ & $\mathbf{100}$ \\[2pt]
    \midrule
    \multicolumn{7}{@{}l}{\textbf{RHF}} \\
    \textit{Regular Sections}\, {\scriptsize (97.4\%)} & $\mathbf{100}$ & \matchscore{93.25}{0.22} & $\mathbf{100}$ & \matchscore{99.874}{0.003} & $\mathbf{100}$ & \matchscore{99.99929}{0} \\[2pt]
    \textit{Non-Regular Sections}\, {\scriptsize (2.6\%)} & \bestmatchscore{80.94}{0.90} & \matchscore{80.00}{0.57} & \bestmatchscore{96.87}{0.22} & \matchscore{94.46}{0.16} & \bestmatchscore{99.512}{0} & \matchscore{98.382}{0} \\[2pt]
    \arrayrulecolor{black!35}
    \cmidrule[0.12pt](l{3pt}r{3pt}){1-7}
    \arrayrulecolor{black}
    \textit{All Sections} & \bestmatchscore{97.72}{0.07} & \matchscore{91.67}{0.16} & \bestmatchscore{99.9799}{0.0014} & \matchscore{99.840}{0.003} & \bestmatchscore{99.99985}{0} & \matchscore{99.99878}{0} \\[2pt]
    \bottomrule
  \end{tabular}
\end{table*}

\section{Results}
Quantum numbers provide a way to distinguish electronic states as a system changes. Here we test how symmetry-based quantum numbers (SQN) can be used to follow individual orbitals across molecular geometries and how the resulting state assignments can improve ML predictions.

We first test whether orbital identities can be recovered as geometries move farther apart, where matching by overlap becomes more difficult. This gives us a basis for asking whether consistent state labels make energies and forces easier to learn. A one-particle system provides a simple example of how quantum numbers let us follow individual states as their energy ranks change. We then show how these state labels help a model learn to predict energies and forces. Next, we ask whether the same strategy helps predict a molecular orbital spectrum, where several molecular orbitals must be followed as the geometry changes. Finally, we follow electronic states during the initial approach of two cis-2-butene molecules in a reaction, keeping each molecule rigid, to show how the energies of the underlying states shape the ground-state energy.

\subsection{Orbital matching along molecular distortions}
We test how reliably SQN and orbital overlap can track individual orbitals along molecular distortions as the sampling density varies.

\paragraph{Methodology}
We compare SQN and orbital overlap for assigning corresponding orbitals at successive sampled geometries. For each operation $g$ of the chosen symmetry group with representation $D(g)$, the SQN response of a normalized orbital $\psi$ is
\[
  \sqn(g,\psi)=\langle\psi|D(g)|\psi\rangle.
\]
In regular sections, the symmetry group stays fixed. Under the conditions of Proposition~\ref{prop:vnw}, states with identical SQN profiles cannot cross on a generic segment, so their energy order within that symmetry class is preserved. We therefore use the energy rank within the class as a principal quantum number to distinguish orbitals with identical SQN profiles. When an interval spans a point of higher symmetry, we locate that point by solving linear equations for the geometric symmetry conditions along the segment. We then match the orbitals at the two sampled geometries by comparing their profiles in the higher-symmetry group. Table~\ref{tab:intramolecular_matching} reports agreement for regular sections, sections with high symmetry points, and both sets pooled. The assignment rules and the geometric detection procedure are detailed in Appendices~\ref{app:global_matching} and~\ref{app:geometric_symmetry_detection}.

\begin{figure}[!htbp]
    \centering
    \includegraphics[width=\columnwidth]{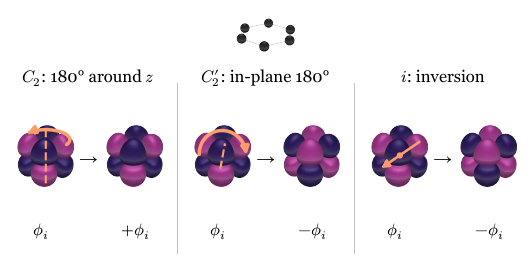}
    \caption{Signed symmetry responses of the third-lowest H\"uckel $\pi$ orbital at a sampled benzene geometry. Each pair shows the same orbital before and after a symmetry operation. A half-turn $C_2$ about the axis perpendicular to the ring gives $+1$. The in-plane half-turn $C_2^{\prime}$ and inversion $i$ each give $-1$. Axes, arcs, and the inversion centre identify the operations, and lobe colours indicate orbital phase.}
    \label{fig:hueckel_symmetry_example}
\end{figure}

\paragraph{The data}
We consider 18 symmetry-distinct, neutral six-membered rings, including benzene and rings in which equal numbers of carbon sites are replaced by boron and nitrogen. This paired substitution keeps the electron count fixed across the series: each molecule has 42 electrons, six of which are represented explicitly in the H\"uckel $\pi$ model. We sample geometries by displacing each equilibrium structure along normal-mode directions and keep the atom numbering fixed throughout each sweep.

The H\"uckel model uses one $\pi$ orbital per ring site, with atom-dependent on-site energies and nearest-neighbour couplings that depend on the bonded atom types and bond lengths. Diagonalizing the resulting six-site Hamiltonian gives the six $\pi$ orbitals used for matching. In the all-electron calculations, restricted Hartree--Fock with the STO-3G basis~\cite{hehre1969sto3g} yields 36 canonical molecular orbitals per geometry, including 21 doubly occupied orbitals.

On regular sections, we use the symmetry subgroup preserved along the segment. For local SQN matching across higher-symmetry points, we use the full signed response vector of the $D_{6h}$ reference group for every molecule. Figure~\ref{fig:hueckel_symmetry_example} illustrates three individual symmetry responses for a benzene $\pi$ orbital.

For each sample count, we compare randomly selected geometries with geometries equally spaced along the sweep coordinate. Both sets are evaluated against a dense reference obtained by tracking orbitals by overlap on a much finer grid. The model and normal-mode constructions are described in Appendices~\ref{app:hueckel_experiments} and~\ref{app:rhf_experiments}.

\begin{figure*}[!tp]
    \centering
    \noindent\makebox[\linewidth][c]{\includegraphics[width=0.96\linewidth]{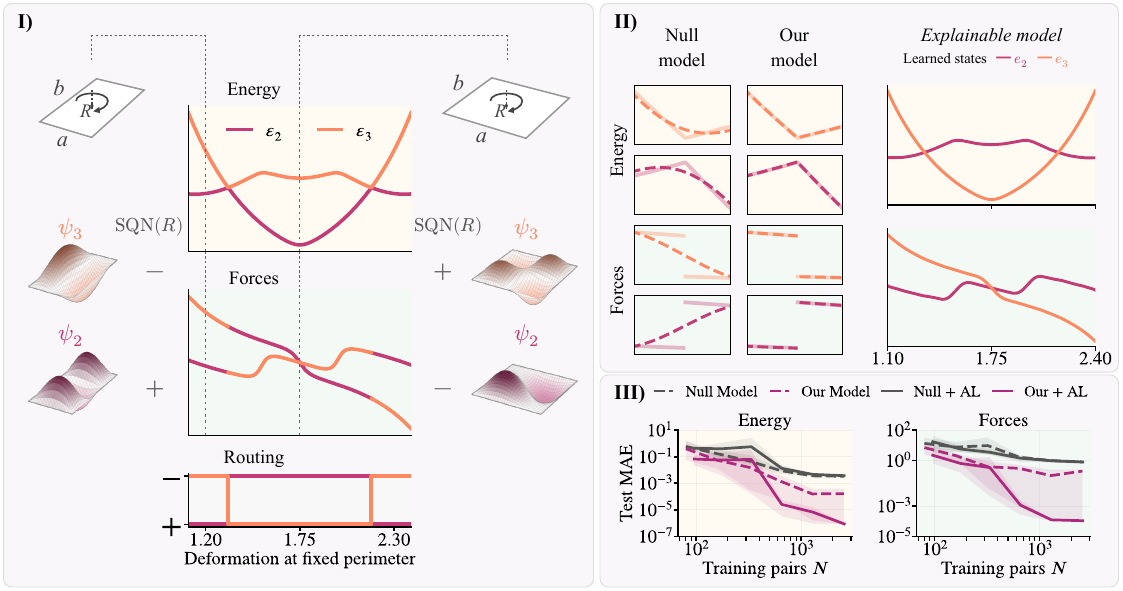}}\par
    \caption{Energies and forces for a coupled particle in a rectangular box along $b=3.5-a$.
    \textbf{I)} Energy ranks $2$ and $3$, wavefunctions and their half-turn characters, and the corresponding forces and routing labels along the sweep.
    \textbf{II)} Reference and predicted energies (top) and forces (bottom) near the left crossing. The left-hand plots show the direct and hard-routed predictions. The right-hand plots show the learned state-specific energies and forces before routing.
    \textbf{III)} Test mean absolute errors for energies (left) and forces (right) as a function of training-set size, with and without active learning (AL) for both models. Curves show means over five seeds, with bands spanning the minimum and maximum.}
    \label{fig:pib_methodology}
\end{figure*}

\paragraph{Discussion}
On regular sections, SQN matching achieves exact agreement with the dense reference for both H\"uckel and RHF at every tested sampling budget (Table~\ref{tab:intramolecular_matching} and Appendix Figure~\ref{fig:intramolecular_matching}). Overlap matching approaches this level as sampling becomes denser. The largest differences are evident in sparsely sampled RHF, where regular-section agreement at five random samples per rank and sweep is $100\%$ for SQN matching and $93.25\%$ for overlap. Non-regular sections are more demanding for both methods. At 1,600 random samples, SQN and overlap reach $99.51\%$ and $98.38\%$, respectively, on RHF sections that span a higher-symmetry point. Since regular sections account for most assignments, pooled scores largely reflect performance there. The full comparison in the Appendix also shows the effect of equidistant sampling. At five samples in non-regular RHF sections, it raises agreement from about $81\%$ to $86\%$ for SQN and from $80\%$ to $84\%$ for overlap.

\subsection{Particle in a 2d-box}
The coupled particle in a rectangular box provides a simple example of how symmetry labels let us follow individual states through a crossing and learn their energies and forces.

\begin{figure*}[!tp]
    \centering
    \includegraphics[width=\textwidth,trim=0 157bp 0 0,clip]{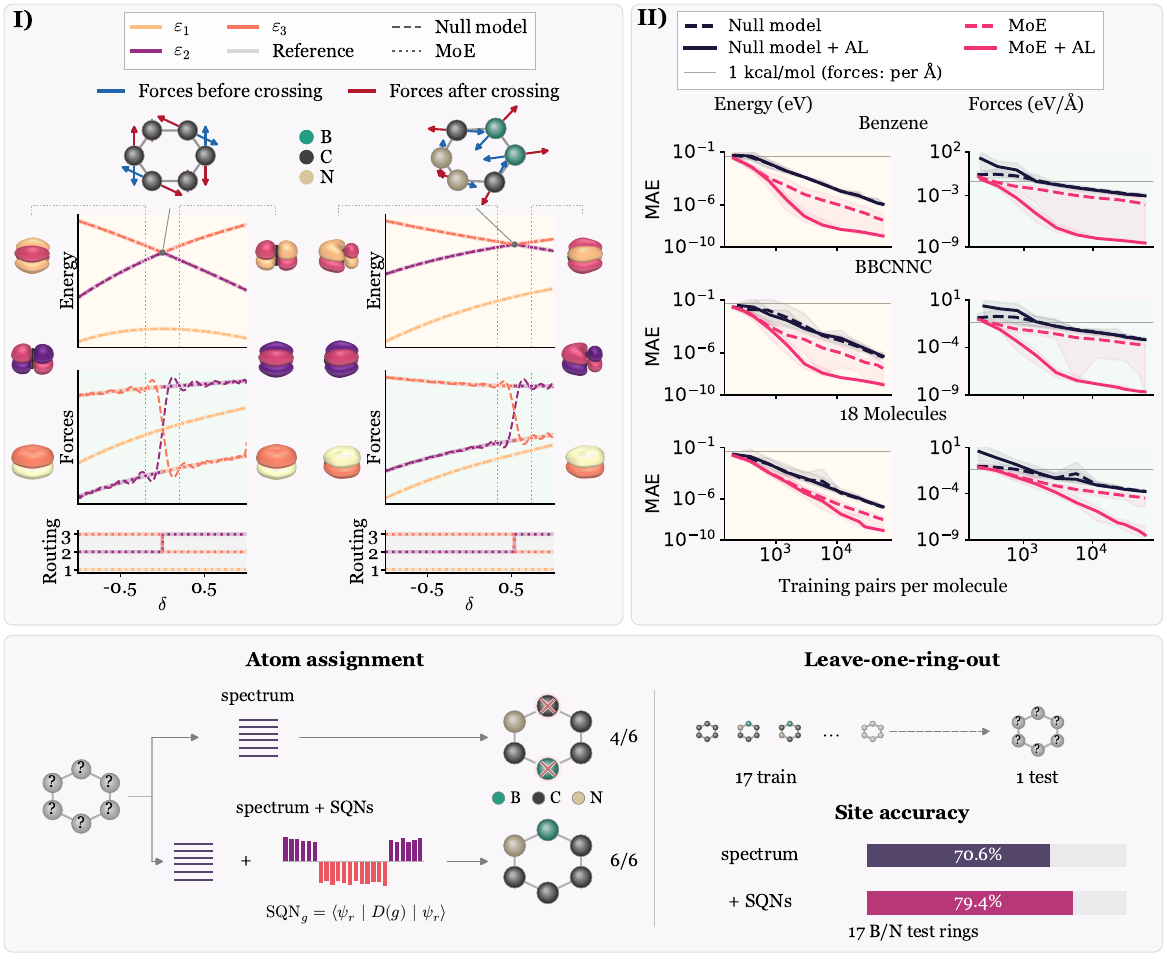}
    \caption{H\"uckel energies and forces along normal modes and the corresponding learning curves.
    \textbf{I)} Benzene mode 2 (left) and BBCNNC mode 6 (right), which crosses away from equilibrium at $\delta\approx0.535$. From top to bottom are the crossing geometries with force projections (blue before and red after the crossing, with equal shaft widths), reference and predicted energies and forces for the three lowest ranks (direct regression and mixture of experts), and learned routing probabilities.
    \textbf{II)} Test MAEs for energy (left) and force (right) versus training pairs per molecule, for benzene, BBCNNC, and the 18-molecule mean. Using Coulomb-matrix inputs and held-out geometry--rank pairs, we compare direct regression and hard interpolation routing, each with and without crossing-targeted augmentation. Regression hyperparameters are selected per model on the inner split. Lines and bands give means and ranges over 20 seeds. Gray lines mark $1\,\mathrm{kcal/mol}$ and the equivalent force over $1\,\text{\AA}$.}
    \label{fig:figure2}
    \label{fig:kernel_learning_overview}
\end{figure*}

\paragraph{The data}
We vary the side lengths of the box at fixed perimeter. At each geometry, we obtain the four lowest reference energies by diagonalizing the coupled-box Hamiltonian in a truncated sine basis. The corresponding forces are obtained from the Hamiltonian derivative along the deformation. Each state is labelled by its symmetry under a half-turn and its energy rank within that symmetry class. The test mean absolute errors (MAEs) in Figure~\ref{fig:pib_methodology}~III) are evaluated on the two displayed energy ranks at held-out geometries. Appendix~\ref{app:pib_experiments} describes the Hamiltonian and data splits. When the energies of two states cross, the energy-ranked curves develop kinks and the corresponding forces jump. To resolve these jumps, we use a dense reference grid to bracket each rank exchange, locate the zero of the energy gap between the two states, and add one training geometry on each side of the crossing. We refer to this procedure as active learning (AL) and describe it in Appendix~\ref{app:pib_active_learning}.

\paragraph{The models and learning}
Both models take the normalized box width $X$ as input and fit energies and forces separately using Gaussian-kernel ridge regression. For energy, the null model predicts directly by rank, $e_{\mathrm{null}}(X,r)=e_r(X)$, while our model combines predictions by state, $e(X,r)=\sum_q p_{q|r}(X)e_q(X)$. Here $e_r$ is the energy regressor for rank $r$, $e_q$ is the energy regressor for state $q$, and $p_{q|r}$ is the probability that state $q$ occupies rank $r$ at geometry $X$. We learn these probabilities from the training state labels using a Gaussian-kernel softmax model with regularized cross-entropy. The same probabilities are used for energy and force predictions. With hard routing, as used in Figure~\ref{fig:pib_methodology}, the model uses the prediction from just the most probable state. Section~\ref{sec:learning_diabatic} describes the model architecture and fitting objectives in~detail.

In panel II, both models use the same training geometries, including four points near the two known crossings. In panel III, we compare both models with and without active learning (AL). Each pair of models uses identical training geometries, and the sample count includes any added points. See Appendix~\ref{app:pib_experiments} for the fitting protocol.

\paragraph{Discussion}
The wavefunctions in Figure~\ref{fig:pib_methodology}~I) retain their even or odd sign pattern under a half-turn as the box deforms. This shared parity identifies the same diabatic state on either side of the crossing, where the two states exchange energy ranks. Following a fixed rank therefore produces a kink in the energy and a jump in the force.

In panel II, the smooth null model rounds off the energy kink and interpolates continuously between the force values on either side of the jump. Hard routing instead switches between the learned states at the predicted crossing, allowing the force to jump as it does in the reference. The right-hand plots show the individual state-specific regressors before routing. Their outputs are easier to interpret than the energy-ranked observations because each curve follows a single state through the crossing.

In panel III, the null model approaches an error plateau for both energies and forces. Without active learning, our model lowers the energy MAE relative to the null model. For forces, the reduction in MAE relative to the null model is much smaller without active learning, particularly at the largest training budget. A routing mistake at even a few test geometries near a crossing can substitute the force from the wrong state, where the two values differ sharply. Sampling on both sides helps the router place the switch. With active learning, our model achieves substantially lower energy and force MAEs than the null model at the larger training budgets. At the largest augmented budget, on identical training geometries, the energy MAE is $8.6\times10^{-7}$ for our model versus $3.7\times10^{-3}$ for the null model. The force MAE is $1.1\times10^{-4}$ versus $7.9\times10^{-1}$. Across budgets and sampling conditions, our model has a lower MAE averaged over the five seeds, with a few exceptions at the level of individual runs.

\subsection{Molecular Orbital Energies for BN-Doped Rings}
As BN-doped benzene rings deform, individual orbitals can exchange ranks in the molecular orbital energy spectrum. We use symmetry-based quantum numbers (SQN) to track individual molecular orbitals across these rank exchanges and test whether doing so improves predictions of orbital energies and the associated forces. This section focuses on the H\"uckel results. The Appendix presents the corresponding restricted Hartree--Fock results for the same ring family (Figure~\ref{fig:hartree_fock_placeholder}).

\paragraph{The data}
We use the same 18 symmetry-distinct six-membered rings as in the orbital-matching benchmark, from benzene to borazine. Boron and nitrogen replace carbon in equal numbers, preserving the six $\pi$ electrons treated explicitly by the six-site H\"uckel model. Its site energies depend on the element, and its couplings between adjacent sites depend on the element pair and bond length.

For each ring, we obtain six normal modes by diagonalizing the Hessian of the reference energy in bond-length space at equilibrium. We generate each sweep as $\boldsymbol{b}_j(\delta)=\boldsymbol{b}^{\mathrm{eq}}+\delta\boldsymbol{u}_j$, where $\boldsymbol{u}_j$ is the normalized mode direction and $\delta$ is the displacement amplitude. The finest reference grid contains 1,601 equally spaced geometries per sweep. The learning curves use multiple training budgets, measured in geometry--rank pairs. At each geometry, diagonalization gives six orbital energies. The corresponding forces are the negative derivatives of those energies with respect to $\delta$. We retain the energies at degeneracies and mask force targets where the derivative is ambiguous. Appendix~\ref{app:hueckel_experiments} gives the model and mode construction. We assign SQN state labels from the selected training geometries using the orbital-matching rules described above: symmetry class and within-class energy rank on regular sections, and direct comparison of the two endpoint profiles in $D_{6h}$ across higher-symmetry points. For active learning (AL), we use the rank exchanges to identify candidate crossings, refine the crossing locations using the H\"uckel energy gaps, and add one training geometry on each side. This refinement determines where to sample around an exchange of already labelled states.

\paragraph{The models and learning}
In Figure~\ref{fig:kernel_learning_overview}\textbf{II)}, both models use regularized Gaussian kernel regression, with separate fits for energies and forces. The energy inputs are flattened Coulomb matrices. The force inputs also include the six components of the sweep direction. The null model fits an energy regressor $e_r$ for each energy rank $r$, while our model fits a regressor $e_q$ for each orbital $q$ identified by its SQN label. We use the same distinction for the force regressors. Both models are evaluated on the same held-out geometry--rank pairs, with and without the same additional samples near crossings.

\begin{figure*}[!t]
    \centering
    \includegraphics[width=\textwidth,trim=0 0 0 303.5bp,clip]{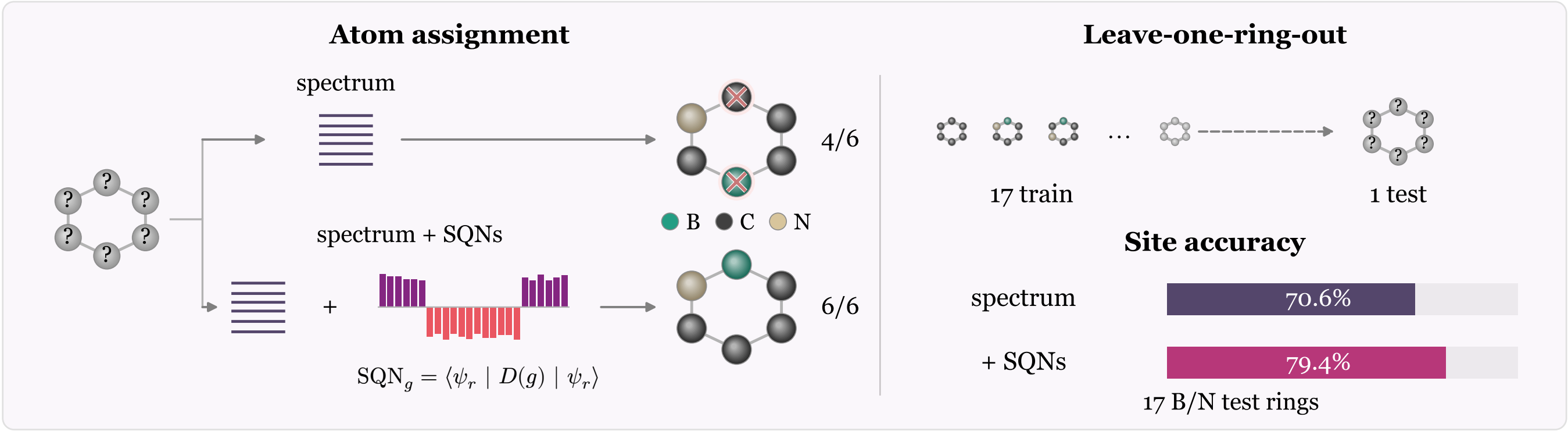}
    \caption{Inverse prediction of ring composition. Spectrum-only and spectrum-plus-SQN inputs predict B, C, or N at six ring sites (turquoise-green, dark, and sand, respectively). Spectral bars are schematic. The SQN chart shows the 24 signed responses of the lowest BCCCCN orbital. In the illustrated pair, aligned by the same ring rotations and reflections used for scoring, adding SQNs corrects both errors (crosses), from 4/6 to 6/6 sites. The leave-one-ring-out schematic shows 17 training rings per fit, including benzene when a B/N ring is held out. Across the 17 B/N test folds, saved predictions improve from 72/102 to 81/102 sites (70.6\% to 79.4\%), with eight rings improved and nine unchanged. Complete reconstructions increase from zero to one.}
    \label{fig:inverse_ring_composition}
\end{figure*}

In the particle-in-a-box example, the routing scores come from a fitted Gaussian-kernel model. Here, for each energy rank, we encode the SQN state label observed at each training geometry as a one-hot vector and interpolate its components linearly along the sweep coordinate $\delta$. A masked softmax converts the positive interpolated scores into state probabilities, with zero weight for states with no support. Hard routing selects the most probable state for the requested energy rank and uses that state for both the energy and force predictions. Section~\ref{sec:learning_diabatic} gives the general model.

\paragraph{Discussion}
Figure~\ref{fig:kernel_learning_overview}\textbf{I)} illustrates exchanges of molecular orbital energy ranks along two representative normal-mode sweeps, one in benzene and one in BBCNNC. An audit of the original grids identified 19 distinct crossing geometries across eight of the 18 rings. In the BBCNNC example, the exchange occurs away from equilibrium. At the crossing, a fixed energy rank switches from one orbital to another, producing an abrupt change in the force field associated with that rank. Near the crossing, the null model exhibits spurious oscillations as its smooth fit tries to capture the jump. Our model learns smooth force curves for the individual orbitales and recovers the jump by switching between them through hard routing.

Figure~\ref{fig:kernel_learning_overview}\textbf{II)} shows learning curves for benzene and BBCNNC individually and averaged over all 18 molecules. Even without active learning, our model reduces both energy and force errors on average. Sampling near crossings further reduces the mean force error at larger training budgets, and BBCNNC illustrates the size of this effect. At the largest budget, active learning lowers our model's force error by several orders of magnitude, with little change in the null model's error.

Figure~\ref{fig:inverse_ring_composition} tests a different use of SQN. For a given spectrum, the symmetry responses provide additional information about the orbitals that helps identify which atoms occupy the ring sites. Adding SQN improves site accuracy from $70.6\%$ to $79.4\%$ across the 17 held-out B/N-containing rings. Eight rings improve and nine are unchanged, with one complete reconstruction when SQN are included. The gain is therefore clearest at the level of individual sites.

\subsection{Tracking Ground and Excited States in a Molecular Reaction}
The Woodward--Hoffmann rules have long explained how orbital symmetry constrains concerted reactions~\cite{fleming2009molecular}. We illustrate the consequences for energies and forces in an extended H\"uckel model of two cis-2-butene molecules undergoing a rigid, suprafacial [2+2] approach. Appendix~\ref{app:trans_cycloaddition} presents the same analysis for the approach of two trans-2-butene molecules. As the molecules approach, two configurations exchange energy ranks. The change in the lowest-energy occupation produces a kink in the ground-state energy and a jump in the corresponding force.

\begin{figure*}[!t]
  \centering
  \includegraphics[width=\textwidth]{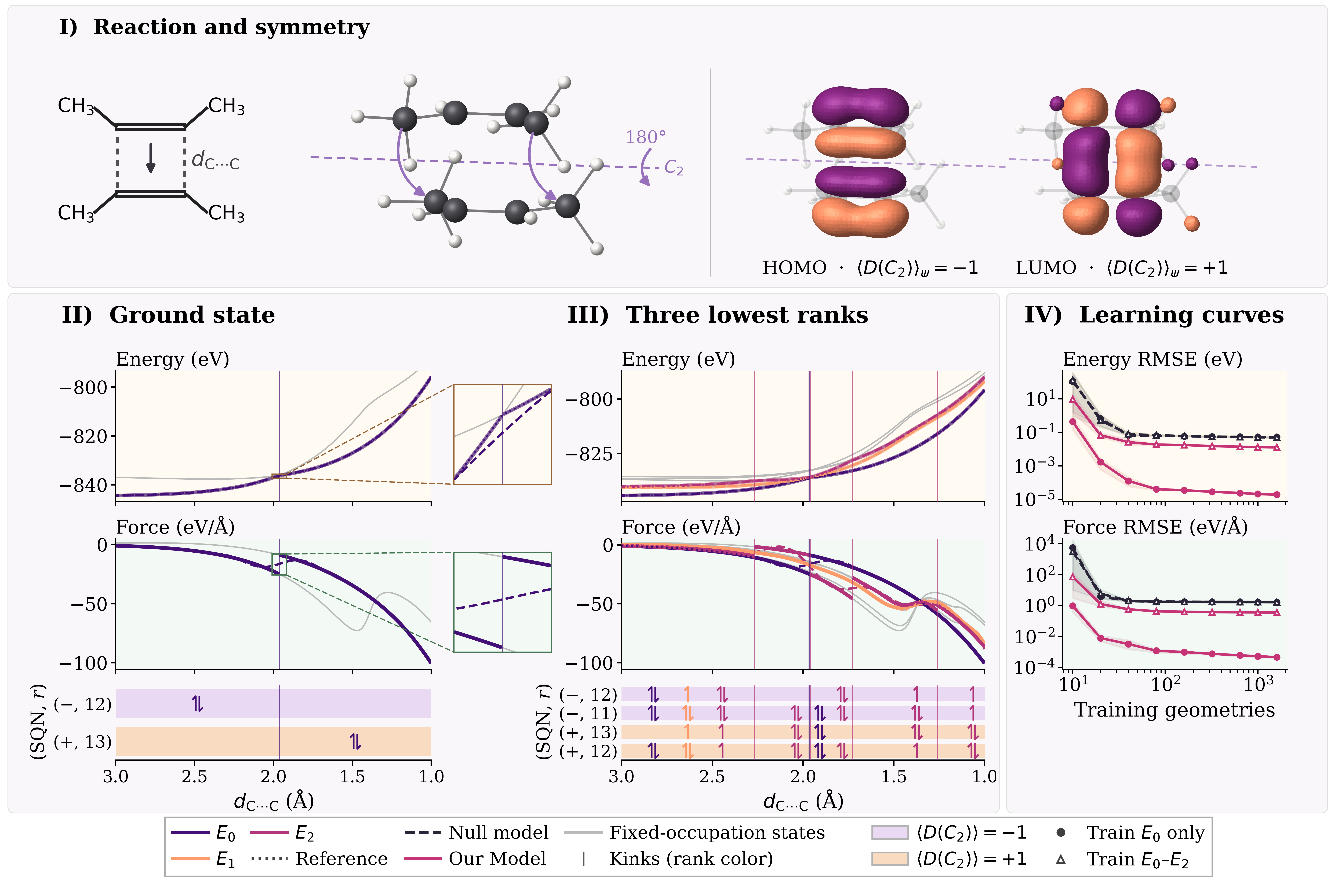}
  \caption{Extended H\"uckel energies and forces along the rigid approach of two cis-2-butene molecules.
  \textbf{I)} Forming C--C contacts at distance $d_{\mathrm{C\cdots C}}$, the $C_2$ half-turn that exchanges the fragments, and the HOMO and LUMO with their signed symmetry responses at $2.05\,\text{\AA}$.
  \textbf{II, III)} Reference and predicted energies and closure forces for fits to $E_0$ alone (II) and to $E_0$--$E_2$ (III). Gray curves show fixed occupations, and colored guides mark rank changes. Insets in II magnify the ground-state crossing near $1.963\,\text{\AA}$. The occupation strips label orbitals by their $C_2$ response and rank within that sector. Arrow colors identify the electronic rank, and paired arrows denote double occupation. In III, subsequent columns show only the ranks whose occupations change.
  \textbf{IV)} Held-out energy and force RMSE for both settings. Lines and bands give means and ranges over three splits, with the three ranks pooled within each split. Both models use matched training geometries with crossing-targeted active learning in each setting.}
  \label{fig:cis_ground_state}
\end{figure*}

\paragraph{The data}
We generate the reaction path by translating two rigid cis-2-butene molecules toward one another while preserving the $C_2$ symmetry that exchanges the fragments. Figure~\ref{fig:cis_ground_state}\textbf{I)} shows the direction of approach and the $C_2$ rotation axis. The approach is a regular path in the sense of the orbital-matching discussion above. The $C_2$ symmetry used for tracking holds throughout the sweep, which contains no intervening higher-symmetry points. The common distance $d_{\mathrm{C\cdots C}}$ of the two forming contacts serves as the reaction coordinate and decreases from $3.0$ to $1.0\,\text{\AA}$. At each geometry, we diagonalize the extended H\"uckel Hamiltonian and form the lowest configuration energies $E_0$, $E_1$, and $E_2$ as sums of orbital energies weighted by their occupation numbers. We compute the closure force from the analytic orbital-energy derivatives as the negative derivative of the configuration energy with respect to the displacement toward closure. We use SQN to track individual molecular orbitals along the approach, identifying each orbital by its signed $C_2$ response and its energy rank within that symmetry sector. We identify each diabatic state by the SQN labels of its occupied molecular orbitals and their occupation numbers. Appendix~\ref{app:extended_hueckel_butene} specifies the extended H\"uckel Hamiltonian, configuration energies, and analytic force calculation.

\paragraph{The models and learning}
Both models predict energy and force separately using regularized Gaussian kernel regression on the contact distance. The null model fits one regressor per energy rank. Our model fits one regressor per fixed orbital occupation, using the SQN configuration labels to group training observations. To make a prediction at a given rank, we interpolate the observed state labels along the distance coordinate and apply a masked softmax. Hard routing selects the most probable state for both the energy and force. Training on $E_0$ alone (panel II) requires two state-specific regressors. Training on $E_0$, $E_1$, and $E_2$ together (panel III) requires six state-specific regressors. A state that appears at multiple ranks uses the same regressor at each rank. All fits and learning curves shown use active learning (AL). Changes in the training configuration labels bracket candidate crossings. We locate the zero of the energy gap and add one training geometry on each side of the crossing. Within each setting, both models receive the same base and additional training geometries.

\paragraph{Discussion}
\begin{figure*}[!t]
  \centering
  \pdfinclusioncopyfonts=1
  \includegraphics[width=\textwidth]{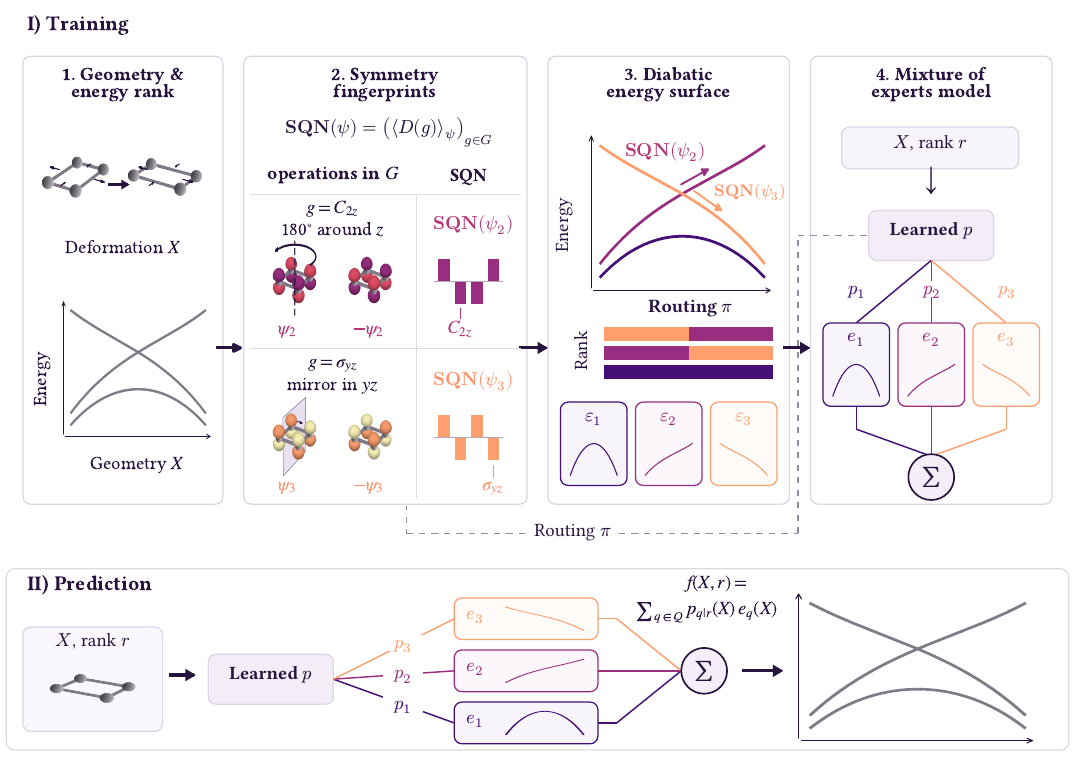}
  \caption{Symmetry-informed learning in a four-site H\"uckel ring.
  \textbf{I)} Energy-ranked observations (1) are labelled using orbital symmetry responses (2) to produce smooth state-specific targets and rank-to-state assignments (3). These supervise the state-specific regressors $e_q$ and routing gate $p$ (4). The isosurfaces illustrate the $C_{2z}$ rotation and $\sigma_{yz}$ reflection. Each SQN chart shows all four signed responses of the chosen $C_{2v}$ group.
  \textbf{II)} At a new geometry, the gate maps the requested energy rank to weights over the state-specific predictions.}
  \label{fig:methodology_overview}
\end{figure*}

The close-up in Figure~\ref{fig:cis_ground_state}\textbf{II)} shows the ground-state switch near $1.963\,\text{\AA}$. The ranked force jumps because the energies of the two fixed-occupation configurations have different slopes at the crossing. The smooth null model interpolates across the jump. Hard routing reproduces the jump by switching between the learned states.

The occupation strips in panels II and III identify the orbitals whose occupations change at each crossing. Each row gives the signed $C_2$ response and the orbital's energy rank within that symmetry sector. An up--down arrow pair denotes two electrons with opposite spins in the same orbital, while a single arrow denotes one electron with no specified spin projection. At the ground-state crossing, the lowest-energy configuration switches from double occupation of the rank-12 orbital in the negative sector to double occupation of the rank-13 orbital in the positive sector. The ground-state energy $E_0$ has one kink, $E_1$ follows a single occupation throughout, and $E_2$ has four kinks. One of the $E_2$ kinks coincides with the ground-state kink because the two configurations exchange ranks there.

At the largest training budget in panel IV, our model trained on $E_0$ alone reduces the held-out energy RMSE from $5.2\times10^{-2}$ to $1.9\times10^{-5}\,\mathrm{eV}$ and the force RMSE from $1.63$ to $4.6\times10^{-4}\,\mathrm{eV}/\text{\AA}$, more than three orders of magnitude in both cases. For models trained on all three ranks, the pooled RMSE decreases by a factor of about four for energy and five for force. The null model gives nearly identical $E_0$ errors in both settings, consistent with fitting each rank independently. Its pooled errors are also close to its $E_0$ errors at this budget.

\section{Methodology}
Figure~\ref{fig:methodology_overview} summarizes how we label diabatic states and learn their energies. For each configuration $X$, we solve $H(X)\psi_r(X)=\varepsilon_r(X)\psi_r(X)$ and order the normalized states by energy rank $r$. A fixed rank may switch between diabatic states at a crossing, giving an energy kink and a force jump. We use \emph{adiabatic} for the energy-ranked states and \emph{diabatic} for states followed continuously by identity along the sweep. This is a static relabelling along the sweep. Nuclear velocities and surface-hopping probabilities do not enter the construction.

\paragraph{Symmetry-based state labels}
For a spatial group $G$, the action on an orbital is $[D(g)\psi](\mathbf z)=\psi(g^{-1}\mathbf z)$. The SQN vector retains one response for each operation,
$\sqnvec(\psi;G)=(\langle\psi|D(g)|\psi\rangle)_{g\in G}$.
On a generic section, the preserved operations commute with $H(X)$. Under the von Neumann--Wigner non-crossing rule, states in the same one-dimensional real symmetry sector keep their relative energy order~\cite{vonNeumann1993}. The SQN profile and the energy rank within that sector then identify the state. Table~\ref{tab:intramolecular_matching} evaluates this assignment on regular sections.

Across an interval containing a higher-symmetry point, we match the two endpoint sets jointly. We evaluate both sets of SQN vectors in a common reference group larger than the symmetry group preserved on the regular sections. We use the full set of signed responses in that reference group and choose the permutation $\sigma$ that minimizes the summed Euclidean distances between the vectors. For example, the ring benchmarks use $D_{6h}$. We preserve certified common symmetry classes and admit only pairs satisfying the energy guard
$|\varepsilon_r(X)-\varepsilon_{\sigma(r)}(X')|\le L\|X'-X\|_2$,
with $L$ selected empirically. The overlap baseline maximizes summed squared orbital overlap on the same pairs. Table~\ref{tab:intramolecular_matching} compares both methods across higher-symmetry points and reports the pooled results. The resulting state labels $q$ give the training assignments $\pi_{q|r}(X)$.

\paragraph{Learning and prediction}
We fit a Gaussian kernel regressor $e_q(X)$ to the energy of each state and use the training assignments to estimate routing weights $p_{q|r}(X)$, using kernel softmax or interpolation as specified in each experiment. Soft routing predicts $f(X,r)=\sum_q p_{q|r}(X)e_q(X)$. Hard routing uses the state with the largest weight. When energies and forces are fitted separately, both use the same assignment. At inference, the input is the system representation and the requested rank. Appendix~\ref{app:extended_methodology} gives the full construction.

\section{Conclusion and Future Work}
Tracking orbital and state identities improves the prediction of energies and forces when those identities exchange energy ranks. In the systems studied here, symmetry-based quantum numbers provide practical labels for this purpose. They let us fit smooth state-specific energies and forces separately and recover the observable associated with a requested rank through routing. In the inverse ring-composition task, the symmetry responses also improve atom-type predictions from the orbital spectrum.

Rank exchanges recur across the molecular orbital spectra in our benchmarks and occur in both ground- and excited-state configurations along molecular deformations. When the energies of two states have different slopes, their exchange produces a kink in the ranked energy and a jump in the corresponding force. These features matter when training smooth force-field models, particularly near crossings where an incorrect state assignment can lead to a large force error.

Future work will investigate how to incorporate symmetry-based state labels and routing into neural networks, including pretrained models for molecular simulation such as OMNI-P3x~\cite{martyka2026omnip3xuniversalneuralnetwork}. Extending the approach to more excited states would also let us test whether the learned states are useful for nonadiabatic dynamics, including surface hopping as implemented in SchNarc~\cite{10.1021/acs.jpclett.0c00527}. The SHNITSEL dataset~\cite{mueller_westermayr2025shnitsel} provides reference data for benchmarking such extensions.

\begin{acknowledgments}
We thank {\fontencoding{T5}\selectfont Nguyễn Thiên Phúc Từ}, Tsz Wai Ko, and Scott Kim for their insightful discussions and helpful feedback.
Thomas Schnake acknowledges support by the Vector Institute's and University of Toronto's Eric and Wendy Schmidt AI in Science Postdoctoral Fellowship Program, a program of Schmidt Sciences.
We acknowledge the support of the Natural Sciences and Engineering Research Council of Canada (NSERC), RGPIN-2023-04853.
This research was undertaken thanks in part to funding provided to the University of Toronto's Acceleration Consortium from the Canada First Research Excellence Fund, grant number: CFREF-2022-00042.
O.A.v.L. has received support as the Ed Clark Chair of Advanced Materials and as a Canada CIFAR AI Chair. 
\end{acknowledgments}

\bibliography{bibliography}

\end{document}

%% file: preamble.tex
\usepackage[T1]{fontenc}
\usepackage[utf8]{inputenc}
\ExplSyntaxOn
\cs_new_protected:Npn \NormalizeBibliographyName #1
  {
    \group_begin:
    \tl_set:Nn \l_tmpa_tl {#1}
    \tl_replace_all:Nnn \l_tmpa_tl {ü} {\"{u}}
    \tl_use:N \l_tmpa_tl
    \group_end:
  }
\ExplSyntaxOff
\DeclareRobustCommand{\bibnamefont}[1]{\NormalizeBibliographyName{#1}}
\DeclareRobustCommand{\citenamefont}[1]{\NormalizeBibliographyName{#1}}
\usepackage{amsmath,amssymb}
\makeatletter
\@ifclassloaded{revtex4-2}{%
  \usepackage{bm}
}{%
  \usepackage{lmodern}
  \usepackage{geometry}
  \usepackage{setspace}
  \usepackage{stix}
  \usepackage{multirow}
  \usepackage{enumitem}
}
\makeatother

\usepackage{graphicx}
\usepackage{placeins}
\usepackage{booktabs}
\usepackage{hyperref}
\usepackage{cleveref}
\usepackage[version=4]{mhchem}
\usepackage{xcolor}

\usepackage[most]{tcolorbox}

\newif\ifshowremarks
\showremarksfalse

\NewDocumentEnvironment{remark}{O{} +b}{%
  \ifshowremarks
    \begin{remarkbox}[#1]#2\end{remarkbox}%
  \fi
}{}

\newtcolorbox{remarkbox}[1][]{
  breakable,
  colback=gray!5,
  colframe=gray!50,
  boxrule=0.5pt,
  arc=2pt,
  left=6pt, right=6pt, top=6pt, bottom=6pt,
  title={Remark#1}
}

\def\beq{\begin{equation}}
\def\eeq{\end{equation}}
\def\bea{\begin{eqnarray}}
\def\eea{\end{eqnarray}}
\def\brcl{\begin{array}{rcl}}
\def\bccl{\begin{array}{ccl}}
\def\blcl{\begin{array}{lcl}}
\def\err{\end{array}}

\newtcolorbox{emphbox}[1]{
  colback=yellow!3,
  colframe=gray!180!black,
  sharp corners=southwest,
  title=#1,
  fonttitle=\bfseries\color{black}
}